\documentclass[journal]{IEEEtran}

\usepackage{booktabs}
\usepackage[table]{xcolor}
\usepackage{cite}
\usepackage{array}
\newcolumntype{H}{>{\columncolor{black!5}}c}

\usepackage{times}
\usepackage[T1]{fontenc}
\usepackage[utf8]{inputenc}
\usepackage{microtype}

\usepackage{amsmath,amssymb,amsfonts}
\newcommand{\cmark}{\textcolor{green!45!black}{\ensuremath{\checkmark}}}
\newcommand{\xmark}{\textcolor{red!75!black}{\ensuremath{\times}}}
\newcommand{\pmark}{\textcolor{orange!85!black}{\ensuremath{\triangle}}}
\usepackage{graphicx}
\usepackage{algorithmic}
\usepackage{algorithm}
\usepackage{stfloats}
\usepackage{placeins}
\usepackage{needspace}
\usepackage{pgfplots}
\pgfplotsset{compat=1.18}

\title{HYPER-MACNET: Task-Aware Hypergraphs for Collective Intelligence in Multi-Agent LLMs}

\author{Qihao~Huang, Shuo~Wang, Yang~Zhang, Zian~Liu, Chaojie~Gu, and Shibo~He%
\thanks{The authors are with the State Key Laboratory of Industrial Control Technology, Zhejiang University, 38 Zheda Road, Hangzhou 310027, China
(e-mail: hqh\_nesc@zju.edu.cn, shuo.wang@zju.edu.cn, zhangyangy@zju.edu.cn, liuxiaoan@zju.edu.cn, gucj@zju.edu.cn, s18he@zju.edu.cn).}%
\thanks{\textit{Corresponding author: Shibo He.}}}

\begin{document}
\maketitle
\raggedbottom
\setcounter{dbltopnumber}{1}

\begin{abstract}
When several large language model (LLM) agents solve different parts of a planning problem, locally acceptable decisions may conflict under shared constraints. We propose \textsc{HYPER-MACNET}, a task-aware hypergraph framework that coordinates these decisions through higher-order collaboration. Each executable hyperedge associates a subtask with a team of agents, a collaboration protocol, and a structured result. The hypergraph represents team membership separately from a directed acyclic graph (DAG) that specifies dependencies between subtask outputs. Within each hyperedge, a deterministic router selects a protocol according to the subtask; across hyperedges, predecessor-aware consistency checks and a shared blackboard propagate intermediate commitments and unresolved conflicts. Task-specific collaboration structures are constructed at inference time without training a topology generator. On 50 complex planning tasks, joint collaboration achieves a constraint satisfaction rate of 73.3\% versus 40.7\% for a matched pairwise replacement (32.56 percentage points higher). On the full 110-task Complex Long-horizon Multi-task (CLM) benchmark, \textsc{HYPER-MACNET} obtains a mean rank of 1.34 versus 3.15 for the strongest evaluated baseline. Across three standard benchmarks, its macro-average score is 70.35 versus 66.32 for the strongest baseline. Agreement between language-model and human rankings reaches 81.9\% in normalized discounted cumulative gain at rank three. These results provide empirical evidence for explicit group-level collaboration and dependency-aware coordination in reasoning tasks with coupled constraints.
\end{abstract}

\section{Introduction}
Large language models (LLMs) support reasoning, language understanding, and code generation through a common natural-language interface \cite{brown2020language,wei2022chain,achiam2023gpt}. Multi-agent systems extend this capability by assigning different responsibilities to LLM instances and allowing them to exchange proposals, criticisms, and intermediate results \cite{wu2024autogen,park2023generative,li2023camel}. Collective performance depends on both agent capabilities and interaction structure. Increasing the number of agents or messages does not necessarily resolve conflicting decisions. Recent analyses of multi-agent failures identify specification, inter-agent alignment, and verification as recurring sources of error \cite{cemri2025multi}.

We focus on cross-domain planning tasks in which constraints span several subtasks. Unlike a collection of independently solvable questions, such tasks require a set of decisions that remain compatible when assembled into a final plan. For example, a deployment plan may need to meet a budget, a deadline, service-coverage requirements, and compliance obligations. A low-cost supplier and an accelerated schedule may each appear acceptable, yet mandatory certification could invalidate both decisions. This distinction complements conventional reasoning benchmarks in mathematics, knowledge, and code \cite{cobbe2021training,hendrycks2020measuring,chen2021evaluating}, where individual answers can often be assessed against a reference or an execution test.

\begin{figure}[!t]
\centering
\includegraphics[width=\columnwidth]{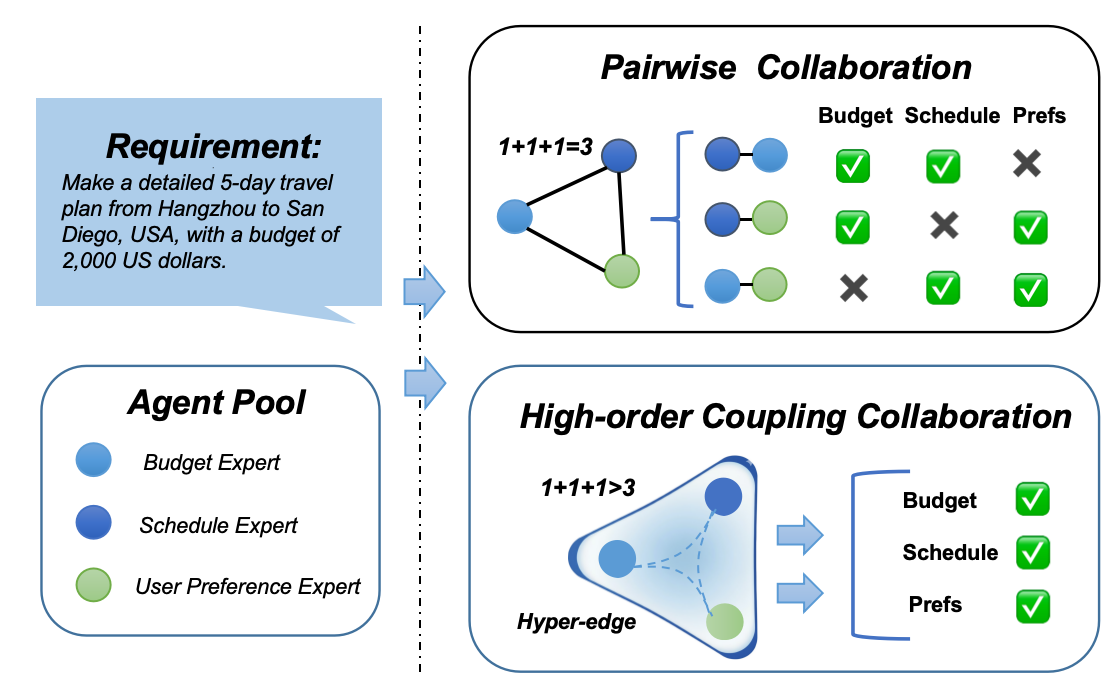}
\caption{Pairwise discussions can satisfy individual constraints while failing to produce a jointly feasible plan. A shared higher-order collaboration unit is intended to coordinate the coupled constraints; the example is illustrative.}
\label{fig:pairwise_joint}
\end{figure}

We call a subproblem \emph{coupled} when its feasibility depends on satisfying interacting constraints. In such a subproblem, independently developed proposals may need to be reconsidered jointly rather than simply concatenated. Figure~\ref{fig:pairwise_joint} illustrates this divide-and-reconcile problem in travel planning. We ask whether explicit, task-specific collaboration units improve constraint satisfaction and how their intermediate commitments can be carried across dependent subtasks.

Hypergraphs provide a direct representation of group membership, allowing a relation to connect more than two participants \cite{battiston2020networks,zhou2006learning}. Studies of higher-order networks motivate the treatment of a group as an interaction unit \cite{battiston2021physics,benson2016higher}. Pairwise communication with shared state can also support group collaboration. Our focus is the execution semantics of a collaboration unit: its members, protocol, output, and dependencies.

Role-based workflows and graph-based orchestration have addressed complementary aspects of this problem \cite{hong2023metagpt,qian2024chatdev,chen2024agentverse,zhuge2024gptswarm,qian2024scaling}. Recent work explicitly models group interactions using hypergraphs. HyperAgent learns task-conditioned communication topologies \cite{zhang2025hyperagent}, while EvoHyper evolves collaboration units that associate agents with shared memory \cite{zhang2026evohyper}. These approaches establish the relevance of higher-order organization beyond pairwise connectivity. We investigate a different aspect of coordination: the execution of interdependent subtasks with explicit output prerequisites, collaboration protocols, and constraint-bearing intermediate records.

In \textsc{HYPER-MACNET}, team membership and task precedence are represented separately. A task-aware hypergraph represents the potentially overlapping teams formed for subtasks, and a directed acyclic graph (DAG) over the indexed hyperedges represents execution precedence. Each hyperedge is associated with a subtask, a collaboration protocol, and an expected output interface. A deterministic router selects among five protocols according to the subtask description and skill tags, enabling teams to follow different procedures without task-specific parameter training. Planner-assigned priorities determine the order of ready hyperedges without overriding their prerequisites.

Later teams also need access to earlier decisions. \textsc{HYPER-MACNET} converts each team output into a canonical record containing claims, constraint status, evidence, and unresolved issues. A prompt-conditioned check compares it with predecessor records before the shared blackboard makes it available to subsequent teams and the final summarizer. The DAG enforces precedence, and the semantic check identifies potential conflicts between decisions.

We evaluate the framework on MMLU\_hard, GSM8K, HumanEval, and CLM, a benchmark of 110 cross-domain planning tasks. Beyond aggregate performance, we examine the effect of replacing joint collaboration with pairwise exchanges on a matched 50-task subset and compare planner-assigned priorities with equal priorities. Human rankings provide a separate reference for the language-model evaluation. Our contributions are threefold:
\begin{itemize}
\item \textbf{Task-aware higher-order collaboration.} We organize reasoning around executable hyperedges that associate a subtask, an overlapping agent team, a collaboration protocol, and a structured result. Subtask-specific protocol selection and role assignment specify how a team produces a joint artifact, rather than specifying communication connectivity alone.
\item \textbf{Dependency-aware inter-hyperedge coordination.} We separate group membership from execution precedence, using a DAG and priority-based scheduling to order ready units. Canonical records and predecessor-aware consistency checking carry intermediate commitments and unresolved issues through the shared blackboard to downstream teams.
\item \textbf{Empirical characterization of higher-order collaboration.} Alongside standard benchmarks and open-ended planning evaluation, we examine joint versus pairwise collaboration using atomic-constraint assessment under matched settings. We also assess priority weighting and component ablations, and compare language-model rankings with human judgments.
\end{itemize}

\section{Related Work}

\paragraph{Structured Reasoning and Agentic Workflows}
Chain-of-thought prompting elicits intermediate reasoning steps \cite{wei2022chain}, while Tree of Thoughts and Graph of Thoughts organize candidate reasoning states for exploration and aggregation \cite{yao2023tree,besta2024graph}. ReAct interleaves reasoning with actions and observations \cite{yao2023react}; Reflexion and Self-Refine use feedback to improve subsequent responses \cite{shinn2023reflexion,madaan2023selfrefine}. Automated Design of Agentic Systems (ADAS) searches over code-defined agent architectures \cite{hu2025adas}, and AFlow applies Monte Carlo tree search to executable workflows \cite{zhang2025aflow}. These approaches organize reasoning states or computational procedures, whereas our focus is the coordination of teams executing dependent subtasks.

\paragraph{Adaptive Multi-Agent Collaboration}
CAMEL, AutoGen, and AgentVerse provide role-based or conversational mechanisms for cooperation among language-model agents \cite{li2023camel,wu2024autogen,chen2024agentverse}. MetaGPT structures cooperation around standard operating procedures and intermediate products, whereas ChatDev coordinates software development through staged conversations \cite{hong2023metagpt,qian2024chatdev}. MDAgents adapts the organization of agents to medical-query complexity \cite{kim2024mdagents}. TopoDIM generates heterogeneous communication structures with diverse interaction modes for decentralized agent execution \cite{sun2026topodim}. In \textsc{HYPER-MACNET}, each protocol and role assignment is tied to a subtask whose output is passed to subsequent teams according to explicit dependencies.

\paragraph{Graph- and Hypergraph-Based Multi-Agent Systems}
GPTSwarm optimizes prompts and graph connectivity \cite{zhuge2024gptswarm}, while MacNet organizes agent interactions through directed acyclic topologies \cite{qian2024scaling}. DyLAN selects agents and constructs query-dependent collaboration networks \cite{liu2024dylan}; AgentPrune reduces unnecessary communication through graph pruning \cite{zhang2025agentprune}. Guided Topology Diffusion (GTD) synthesizes task-adaptive communication graphs through a guided iterative process that accounts for multiple objectives \cite{jiang2026gtd}.

Hypergraphs represent set-valued interactions and have been used for higher-order representation learning \cite{battiston2020networks,zhou2006learning,feng2019hypergraph,yadati2019hypergcn}, multi-agent reinforcement learning (HyperComm), and multi-agent forecasting (Hypertron) \cite{zhu2024hypercomm,tian2022hypertron}. For LLM agents, HyperAgent employs hypergraph convolution and a sparsity-regularized variational autoencoder to construct task-conditioned group communication topologies \cite{zhang2025hyperagent}. EvoHyper couples group membership with shared memory and changes the resulting hypergraph during execution to adapt collaboration units and reduce redundant context \cite{zhang2026evohyper}. Rather than learning or evolving a communication topology, \textsc{HYPER-MACNET} associates each indexed hyperedge with a subtask and uses a separate DAG to coordinate the resulting artifacts.

\paragraph{Shared Memory and Dependency-Aware Coordination}
Generative Agents retrieves observations and synthesized reflections from memory to support planning \cite{park2023generative}, and Reflexion retains verbal feedback across attempts \cite{shinn2023reflexion}. MetaGPT uses role-specific intermediate products to coordinate work \cite{hong2023metagpt}; EvoHyper further integrates collaboration structure with group memory \cite{zhang2026evohyper}. In contrast to treating all completed outputs as interchangeable context, \textsc{HYPER-MACNET} identifies prerequisite records through a subtask-level DAG. A successor receives these records alongside the current blackboard snapshot, and its canonical record is checked against its predecessors. The resulting records retain constraint status and unresolved issues across subtask boundaries.

\paragraph{Multi-Agent Verification and Evaluation}
Multi-agent debate improves reasoning through exchanged arguments \cite{du2023improving}, while ChatEval applies agent interaction to evaluation \cite{chan2023chateval}. Studies of multi-agent failures and language-model planning highlight the difficulty of verification and satisfying task requirements \cite{cemri2025multi,valmeekam2023planning}. For open-ended outputs, G-Eval uses explicit criteria and structured scores \cite{liu2023geval}; MT-Bench and Chatbot Arena investigate agreement with human preferences and judge biases \cite{zheng2023judging}. We complement aggregate language-model rankings with atomic-constraint assessment and human ranking calibration. The matched joint--pairwise comparison isolates the tested within-team collaboration procedure.

\section{Hypergraph Construction and Structural Alignment}
\label{sec:hypergraph_construction}

A weighted hypergraph represents agent teams, and a DAG over its indexed hyperedges represents dependencies between subtasks. Teams can overlap without an execution dependency; disjoint teams can also depend on each other's results.

\subsection{Formal Definition}
\label{sec:hypergraph_def}

Let $\mathcal H=(\mathcal V,\mathcal E,w)$ be a weighted hypergraph, where $\mathcal V=\{v_i\}_{i=1}^{N}$ and $\mathcal E=\{e_k\}_{k=1}^{M}$. We use indexed hyperedges $e_k=(k,S_k)$ with $S_k\subseteq\mathcal V$ and $|S_k|\geq 2$. The index distinguishes subtasks even when their member sets coincide. The incidence matrix $\mathbf I\in\{0,1\}^{N\times M}$ is defined by $I_{ik}=\mathbf 1[v_i\in S_k]$. A column represents the members of one collaboration unit, while a row identifies all units in which an agent participates. The weight function $w:\mathcal E\to\mathbb R_{>0}$ assigns $w_k=w(e_k)$, a planner estimate of subtask importance, uncertainty, or difficulty. It is a scheduling priority and prompt input, not an edge probability or a numerical coefficient for averaging agent outputs.

\subsection{Node--Agent Alignment}
\label{sec:hypergraph_alignment_summary}

Let $\mathcal A=\{a_i\}_{i=1}^{N}$ be the agent pool, with $v_i\leftrightarrow a_i$ for $i=1,\ldots,N$. Agents share a base language model but differ in role prompts and private memory states. The team associated with $e_k$ is $\mathcal A_k=\{a_i\mid v_i\in S_k\}$. An agent may serve on several teams, possibly with a different role in each. Membership specifies who participates, not the order of model calls inside the team.

\subsection{Hyperedge--Subtask Mapping and Dependency DAG}
\label{sec:hyperedge_task_dag}

Let $\mathcal T_{\mathrm{sub}}=\{\tau_k\}_{k=1}^{M}$ denote the indexed subtasks. The mapping $\psi:\mathcal E\to\mathcal T_{\mathrm{sub}}$, $\psi(e_k)=\tau_k$, associates each team with a subtask specification, including the required skills and expected output interface. We describe its executable collaboration unit by
\[
\mathcal U_k=(e_k,\tau_k,\Pi_k,w_k),
\]
where $\Pi_k$ is the collaboration protocol instantiated through mode selection and role assignment in Section~\ref{subsec:hyper_macnet_m2}. Executing $\mathcal U_k$ produces the subtask artifact $y_k$; $e_k$ specifies the team membership.

To specify dependencies between artifacts, we construct a directed acyclic graph $\mathcal G_E=(\mathcal E,\mathcal F)$. An arc $(e_\ell,e_k)\in\mathcal F$ means that the artifact of $\tau_\ell$ is a prerequisite for $\tau_k$. Define the direct predecessor indices as
\begin{equation}
\label{eq:pred_set}
\mathrm{pred}(k)=\{\ell\mid(e_\ell,e_k)\in\mathcal F\}.
\end{equation}
The DAG describes precedence rather than agent connectivity. Prerequisites may arise from information requirements, logical dependencies, or verification steps. Overlap between $S_\ell$ and $S_k$ neither implies nor is required by an arc in $\mathcal F$.

Module~1 constructs $(\mathcal H,\mathcal G_E,\psi)$ from the task $q$, the agent pool $\mathcal A$, and optional context $\mathcal K$. The subsequent modules use the membership relation to instantiate collaboration protocols and the DAG to determine when their artifacts can be consumed.

\begin{figure*}[!t]
\centering
\includegraphics[width=0.98\textwidth]{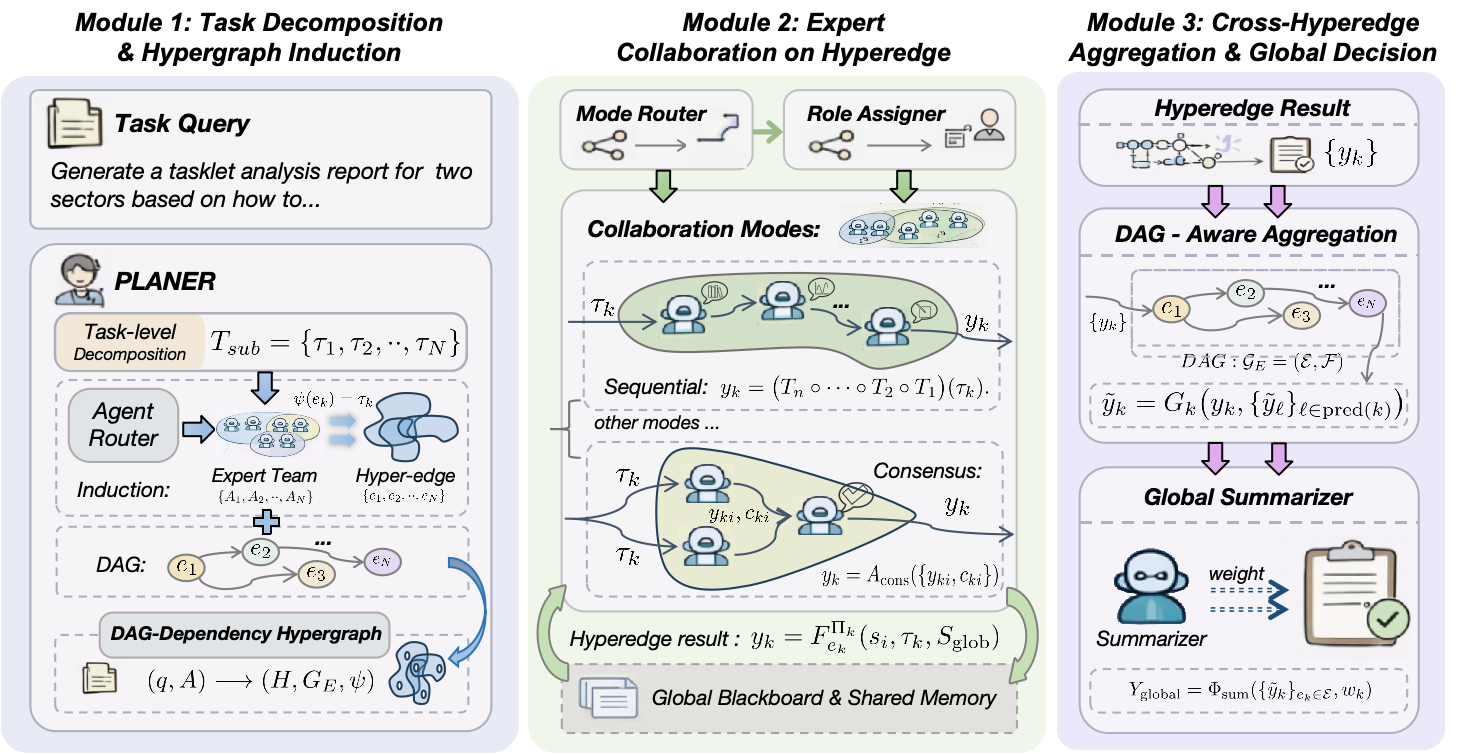}
\caption{The \textsc{HYPER-MACNET} workflow: task decomposition and hyperedge induction, mode-routed collaboration with a shared blackboard, and DAG-aware aggregation of intermediate results.}
\label{fig:architecture}
\end{figure*}
\section{HYPER-MACNET Architecture}
\label{sec:hyper_macnet}

The architecture comprises (i) task decomposition and hypergraph induction, (ii) expert collaboration within each hyperedge, and (iii) cross-hyperedge coordination and global synthesis (Fig.~\ref{fig:architecture}). The second and third modules are interleaved during inference: a ready team produces its artifact, which is canonicalized and recorded before any dependent team can execute. Algorithm~\ref{alg:overview} gives the abstract execution procedure, and Algorithm~\ref{alg:hyperedge} expands the within-team step.

\begin{algorithm}[!b]
\caption{\textsc{HYPER-MACNET}: task-aware collaboration}
\label{alg:overview}
\small
\begin{algorithmic}[1]
\REQUIRE Task $q$, agents $\mathcal A$, optional context $\mathcal K$
\ENSURE Final answer $y_{\mathrm{global}}$
\STATE Initialize blackboard $\mathcal B\leftarrow\varnothing$
\STATE $\mathcal T_{\mathrm{sub}}\leftarrow\mathrm{Decompose}(q,\mathcal K)$
\FOR{each $\tau_k\in\mathcal T_{\mathrm{sub}}$}
\STATE $\mathcal A_k\leftarrow\mathrm{RouteAgents}(\tau_k,\mathcal A)$
\STATE $e_k\leftarrow\mathrm{BuildHyperedge}(k,\mathcal A_k)$
\STATE Assign $w_k$; set $\psi(e_k)=\tau_k$
\ENDFOR
\STATE Build $\mathcal H$ and acyclic dependency graph $\mathcal G_E$
\STATE $\mathcal D\leftarrow\varnothing$ \COMMENT{completed indices}
\WHILE{$|\mathcal D|<M$}
\STATE $\mathcal Q\leftarrow\{k\in\{1,\ldots,M\}\setminus\mathcal D:$
\STATE \hspace{\algorithmicindent}$\mathrm{pred}(k)\subseteq\mathcal D\}$
\STATE Select $k\in\mathcal Q$ of highest $w_k$; break ties by planner order
\STATE $R_k\leftarrow\mathrm{ReadPred}(e_k,\mathcal G_E,\mathcal B)$
\STATE $y_k\leftarrow\mathrm{HyperedgeCollaborate}(e_k,\tau_k,$
\STATE \hspace{\algorithmicindent}$\mathcal A_k,R_k,\mathcal B)$
\STATE $\tilde r_k\leftarrow\mathrm{Canonicalize}(y_k,\tau_k,R_k,w_k,\mathcal B)$
\STATE Write $\tilde r_k$ to $\mathcal B$; $\mathcal D\leftarrow\mathcal D\cup\{k\}$
\ENDWHILE
\STATE \textbf{return} $\Phi_{\mathrm{sum}}(\mathcal B,\mathcal G_E,\{w_k\})$
\end{algorithmic}
\end{algorithm}

\subsection{Module 1: Task Decomposition and Hypergraph Induction}
\label{subsec:hyper_macnet_m1}

Given $q$ and optional $\mathcal K$, a planner decomposes the problem into structured subtasks. Each $\tau_k$ contains a subproblem description, skill tags for expert routing, and an expected output interface (e.g., code, structured arguments, statistics, or formatted text). An expert router selects $\mathcal A_k\subseteq\mathcal A$, inducing $S_k=\{v_i\mid a_i\in\mathcal A_k\}$ and $e_k=(k,S_k)$. The planner assigns $w_k$ and specifies the dependency arcs $\mathcal F$. This construction occurs at inference time without a learned topology generator.

A subtask becomes ready once all its predecessors have written their records to the blackboard. Among ready subtasks, the scheduler selects the one with the highest planner weight $w_k$, breaking ties by planner order.

\begin{table*}[t]
    \centering
    \small
    \setlength{\tabcolsep}{6pt}
    \renewcommand{\arraystretch}{1.1}
    \caption{Standard-benchmark comparison. Mul. denotes multiple agents (\cmark: yes; \xmark: no). Ada. summarizes adaptive organization in the evaluated variants: \cmark, task-dependent teams and subtask-specific collaboration protocols; \pmark, adaptation within a prescribed workflow or graph optimization; \xmark, fixed organization. Avg. is the unweighted macro-average of the three benchmark scores.}
    \label{tab:our_main_results}
    \begin{tabular}{lcccccc}
        \toprule
        \rowcolor{black!5}
        \textbf{Method} & \textbf{Mul.} & \textbf{Ada.} & \textbf{MMLU\_hard} & \textbf{GSM8K} & \textbf{HumanEval} & \textbf{Avg.} \\
        \midrule
        \multicolumn{7}{c}{\emph{Single-Agent Methods}} \\
        \midrule
        Vanilla                & \xmark & \xmark & 41.65 & 68.16 & 43.29 & 51.03 \\
        CoT                    & \xmark & \xmark & \underline{52.22} & 74.26 & 60.98 & 62.49 \\
        AutoGPT                & \xmark & \pmark & 45.68 & 67.47 & 48.09 & 53.75 \\
        \midrule
        \multicolumn{7}{c}{\emph{Static Multi-Agent Topologies (MacNet variants)}} \\
        \midrule
        Graph--Chain           & \cmark & \xmark & 44.06 & 66.26 & 32.72 & 47.68 \\
        Graph--Star            & \cmark & \xmark & 44.27 & 67.90 & 55.49 & 55.89 \\
        Graph--Tree            & \cmark & \xmark & 43.89 & 69.00 & 48.78 & 53.89 \\
        Graph--Mesh            & \cmark & \xmark & 43.89 & 67.40 & 51.22 & 54.17 \\
        Graph--Layer           & \cmark & \xmark & 43.69 & 68.08 & 49.39 & 53.72 \\
        Graph--Random          & \cmark & \xmark & 44.19 & 67.40 & 52.44 & 54.68 \\
        \midrule
        \multicolumn{7}{c}{\emph{Multi-Agent Frameworks}} \\
        \midrule
        MetaGPT                & \cmark & \pmark & 46.54 & 67.68 & 64.41 & 59.54 \\
        GPTSwarm               & \cmark & \pmark & 47.30 & \underline{78.43} & 49.69 & 58.47 \\
        AgentVerse             & \cmark & \pmark & 50.06 & 76.33 & \textbf{72.56} & \underline{66.32} \\
        \rowcolor{black!8}
        \textbf{\textsc{HYPER-MACNET (Ours)}}
                               & \cmark & \cmark & \textbf{60.09} & \textbf{79.63} & \underline{71.34} & \textbf{70.35} \\
        \bottomrule
    \end{tabular}
\end{table*}
\subsection{Module 2: Expert Collaboration on Hyperedges}
\label{subsec:hyper_macnet_m2}

For a ready hyperedge $e_k$, write $n_k=|\mathcal A_k|$ and let $\mathbf s_k=(s_i)_{a_i\in\mathcal A_k}$ denote the local states of its members immediately before execution. Let $\mathcal B_{<k}$ denote the blackboard snapshot at that point, and $R_k=\{\tilde r_\ell\mid\ell\in\mathrm{pred}(k)\}$ the required predecessor records. The collaboration context is represented by $\mathcal C_k=(\tau_k,R_k,\mathcal B_{<k})$. The executable unit induces a state transition
\[
(y_k,\mathbf s_k^+)=\mathcal F_{\mathcal U_k}(\mathbf s_k,\mathcal C_k),
\]
where $\mathbf s_k^+$ contains the updated local states. These states may be read by the same agents when they participate in later units. The operator represents the sequence of LLM calls specified by the protocol.

\paragraph{Mode and role routing}
The deterministic router selects $m_k=\pi_{\mathrm{mode}}(\tau_k,e_k)\in\mathcal M$ from five predefined modes. It scores fixed lexical cues in the description and skill tags, selects the highest-scoring mode, defaults to Consensus if no cue matches, and resolves ties in the order reported in Appendix~\ref{app:router_details}. The router requires no additional LLM call or trainable parameters. Role assignment $\pi_{\mathrm{role}}^{(k)}:\mathcal A_k\to\mathcal L$ maps the team members to protocol-specific roles in the role set $\mathcal L$. Together, $\Pi_k=(m_k,\pi_{\mathrm{role}}^{(k)})$ specifies the interaction procedure. Planner weights affect scheduling and subsequent prompts, not mode selection.

Each protocol produces one subtask artifact $y_k$. In Consensus, agents propose solutions and critique one another's proposals, then an integrator reconciles them. In Sequential, agents refine a single draft in planner order. In Brainstorming, agents independently generate alternatives for an integrator to select and combine. In Leader/Decider, advisors supply evidence and a designated leader makes the decision. In Supervisor/Critic, a supervisor reviews the draft and the team revises it once. Table~\ref{tab:mode_traces} gives the call count for each protocol.

\subsection{Module 3: Cross-Hyperedge Aggregation and Global Decision}
\label{subsec:hyper_macnet_m3}

Let $\rho$ denote the realized topological order, and let $\mathcal B_{<k}$ contain the canonical records of units that precede $e_k$ in $\rho$, irrespective of their original subtask indices. The required predecessor records $R_k$ are a subset of this snapshot. Other completed records supply context but do not substitute for a required predecessor.

\paragraph{Canonical result packaging}
The output $y_k$ is normalized into a structured textual record
\begin{equation}
\label{eq:pack}
r_k=\Phi_{\mathrm{pack}}(y_k,\tau_k,\mathcal B_{<k}).
\end{equation}
The textual record retains claims, constraint status, evidence, unresolved issues, and dependency links, allowing later teams to use earlier decisions without receiving the entire dialogue history.

\paragraph{Predecessor-aware consistency checking}
The canonicalization step examines the record against its required predecessors and the current context:
\begin{equation}
\label{eq:pred_agg_text}
\tilde r_k=\operatorname{Canon}_k(r_k,R_k,\mathcal B_{<k},w_k).
\end{equation}
A single call packages the result and checks it against predecessor records. If commitments conflict, the record flags the issue for downstream teams. The weight $w_k$ also conditions this prompt. As a result, replacing planner weights can change both the order-dependent context and the information supplied to canonicalization and final synthesis.

After the call, the abstract blackboard update is $\mathcal B\leftarrow\mathcal B\cup\{(k,\tilde r_k)\}$. Indexing records by subtask preserves the distinction between different executions of the same team. Subsequent units receive the required records and the available snapshot. The DAG controls record availability, and the records carry commitments and unresolved issues across teams.

\paragraph{Global decision}
When all units have completed, the final blackboard $\mathcal B$ contains the indexed canonical records. The global summarizer synthesizes a solution using the records, dependency graph, and planner weights:
\begin{equation}
\label{eq:global_decision}
y_{\mathrm{global}}=\Phi_{\mathrm{sum}}(\mathcal B,\mathcal G_E,\{w_k\}_{k=1}^{M}).
\end{equation}
\section{Experiments}

\begin{table*}[t]
    \centering
    \small
    \setlength{\tabcolsep}{8pt}
    \renewcommand{\arraystretch}{1.15}
    \caption{CLM rankings by four LLM judges (mean $\pm$ standard deviation; lower is better). All methods use the same evaluation protocol.}
     \label{tab:clm_ranking}
    \begin{tabular}{lccccc}
        \toprule
        \rowcolor{black!5}
        \textbf{Method} & \textbf{GPT-5.4} & \textbf{DeepSeek-V4} &
        \textbf{Gemini3.1-Pro} & \textbf{Claude-Opus} & \textbf{Avg.} \\
        \midrule
        Vanilla    & 3.50 $\pm$ 1.53 & 4.02 $\pm$ 0.99 & 4.36 $\pm$ 1.35 & 4.38 $\pm$ 1.41 & 4.07 $\pm$ 1.38 \\
        CoT        & 6.22 $\pm$ 1.08 & 6.58 $\pm$ 0.87 & 6.70 $\pm$ 0.75 & 6.46 $\pm$ 1.14 & 6.49 $\pm$ 0.99 \\
        MacNet     & 4.04 $\pm$ 1.77 & 3.60 $\pm$ 1.54 & 3.08 $\pm$ 1.44 & 3.76 $\pm$ 1.50 & 3.62 $\pm$ 1.60 \\
        MetaGPT    & 4.04 $\pm$ 1.61 & 4.78 $\pm$ 1.14 & 4.54 $\pm$ 1.43 & 4.46 $\pm$ 1.00 & 4.46 $\pm$ 1.34 \\
        GPTSwarm   & 4.98 $\pm$ 1.79 & 5.42 $\pm$ 1.04 & 4.28 $\pm$ 1.71 & 4.60 $\pm$ 1.65 & 4.82 $\pm$ 1.63 \\
        AgentVerse & 3.80 $\pm$ 1.51 & 2.26 $\pm$ 1.11 & 3.68 $\pm$ 1.80 & 2.84 $\pm$ 1.49 & 3.15 $\pm$ 1.62 \\
        \rowcolor{black!8}
        \textbf{\textsc{HYPER-MACNET (Ours)}}
                   & \textbf{1.40 $\pm$ 0.80} & \textbf{1.28 $\pm$ 0.45} & \textbf{1.46 $\pm$ 0.67} &
                     \textbf{1.24 $\pm$ 0.47} & \textbf{1.34 $\pm$ 0.62} \\
        \bottomrule
    \end{tabular}
\end{table*}
\subsection{Tasks and Datasets}

We evaluate \textsc{HYPER-MACNET} on standard reasoning and code benchmarks: MMLU\_hard (a curated subset of formal and quantitative MMLU subjects~\cite{hendrycks2020measuring}), GSM8K~\cite{cobbe2021training}, and HumanEval~\cite{chen2021evaluating}. The MMLU\_hard subject list is given in Appendix~\ref{app:exps}.

We additionally evaluate on \textbf{CLM} (\textbf{C}omplex \textbf{L}ong-horizon \textbf{M}ulti-task), a dataset of
110 multi-step, cross-domain tasks spanning six application areas. Each task specifies explicit goals and typically includes 3--4 high-level requirement clauses
(e.g., physical/temporal, safety/robustness, economic/resource, and ethics/compliance),
which are decomposed into atomic auditable constraints for the controlled analyses;
dataset statistics are provided in Appendix~\ref{app:figtab}.

\subsection{Baselines and Implementation Details}

\label{sec:exp_baselines}

\paragraph{Backbone and shared settings}
Within each benchmark, all methods use the same backbone (\texttt{gpt-4o} for CLM and \texttt{gpt-3.5-turbo} for the standard benchmarks), decoding settings, and total output-token budget per task: $L{=}4096$ for the standard benchmarks and $L{=}16384$ for CLM.
External tools and retrieval are disabled. All multi-agent methods use $N{=}4$ agents on the standard benchmarks and $N{=}5$ on CLM.
A common instruction template and output format limit differences in formatting and verbosity; Appendix~\ref{app:figtab} gives a CLM example and the output instructions. Temperatures are 0.1 for structured planner and canonicalization calls and 0.2 for agent-generation calls. Top-$p$ remains at the provider default of 1.0, and each call is capped at 4096 output tokens. Each method produces one output per task per run. Ten repeated judging runs are used separately to estimate judge reliability.

\paragraph{Baselines}
We compare against (i) a single-agent chain-of-thought \cite{wei2022chain} baseline, (ii) AutoGPT-style \cite{torantulino2023autogpt} self-looping single-agent planning, (iii) generic multi-agent frameworks (MetaGPT \cite{hong2023metagpt}, GPTSwarm \cite{zhuge2024gptswarm}, AgentVerse \cite{chen2024agentverse}), and (iv) graph-based multi-agent coordination (MacNet \cite{qian2024scaling}) instantiated with fixed chain, star, tree, mesh, layer, and random topologies. Graph--Random is the primary MacNet baseline, while Table~\ref{tab:our_main_results} reports all six variants.
For each baseline, we retain the corresponding algorithm and use the same backbone, output format, and budget setting. The CLM comparison uses the seven methods listed in Table~\ref{tab:clm_ranking}; the additional static graph variants and AutoGPT-style baseline are reported in the standard-benchmark comparison.

\subsection{Evaluation Metrics and Judging Protocol}

\paragraph{Objective benchmarks}
For MMLU\_hard, we report accuracy averaged over repeated runs.
For GSM8K, we report answer accuracy under the official evaluation script.
For HumanEval, we follow the official evaluation protocol and report pass@1.

\paragraph{CLM: LLM-as-a-judge}
CLM solutions are open-ended and must satisfy several criteria. We evaluate them with four LLM judges: GPT-5.4, DeepSeek-V4, Gemini3.1-Pro, and Claude-Opus.
All methods use the same output template. Before judging, we remove method identities and randomly permute the candidates.
Each judge scores and ranks the solutions using six criteria: solution cost-effectiveness, feasibility, completeness, final impact, scalability, and alignment with the task. Solution cost-effectiveness refers to the implementation and operating cost of the proposed plan, not the inference-token cost reported separately in Fig.~\ref{fig:token}.
We report means and standard deviations over the recorded task-level ranks. Judging is repeated $K=10$ times. Across the four judges, Kendall's $W$ ranges from 0.84 to 0.87; ICC$(3,10)$ exceeds 0.94 for 18 of the 24 judge--dimension combinations. Appendix~\ref{app:impl} describes the scoring rubric, repeated-judging reliability analysis, and human-ranking calibration.

\paragraph{Multiple-method comparison}
We compare the seven methods on CLM using a task-level Friedman test with six degrees of freedom, followed by pairwise Wilcoxon signed-rank tests comparing \textsc{HYPER-MACNET} against each baseline, with Holm correction for multiple comparisons. All six comparisons remain statistically significant after correction (adjusted $p<0.005$), with matched-pairs rank-biserial correlations ranging from $0.80$ to $0.95$.

\begin{table*}[t]
    \centering
    \small
    \setlength{\tabcolsep}{5pt}
    \renewcommand{\arraystretch}{1.15}
    \caption{CLM scores across six dimensions, reported as percentage differences from Vanilla (zero-change reference).}
    \label{tab:clm_dimensions}
    \begin{tabular}{lcccccH}
        \toprule
        \rowcolor{black!5}
        \textbf{Dimension} & \textbf{CoT} & \textbf{AgentVerse} & \textbf{MacNet} & \textbf{MetaGPT} & \textbf{GPTSwarm} & \textbf{\textsc{HYPER-MACNET}} \\
        \midrule
        Solution cost-effectiveness & -9.30\% & 5.58\% & 3.88\% & 0.59\% & -0.31\% & \textbf{16.32\%} \\
        Feasibility          & -7.36\% & 1.80\% & 1.65\% & 1.06\% & -0.42\% & \textbf{8.11\%} \\
        Completeness         & -16.58\% & 9.83\% & 5.61\% & 1.49\% & -1.09\% & \textbf{21.57\%} \\
        Final impact         & -14.14\% & 9.76\% & 3.22\% & 0.96\% & 0.01\% & \textbf{22.12\%} \\
        Scalability          & -12.33\% & 6.18\% & 2.11\% & -0.98\% & -1.05\% & \textbf{15.62\%} \\
        Alignment with task  & -10.69\% & 4.44\% & 0.39\% & 0.51\% & -0.81\% & \textbf{9.11\%} \\
        \bottomrule
    \end{tabular}
\end{table*}

\subsection{Performance on Standard Benchmarks}
Table~\ref{tab:our_main_results} reports the standard-benchmark results. \textsc{HYPER-MACNET} achieves a macro-average of 70.35, compared with 66.32 for AgentVerse, the strongest baseline on this aggregate. It has the highest scores on MMLU\_hard (60.09) and GSM8K (79.63). On HumanEval, it scores 71.34, below AgentVerse's 72.56.

\subsection{Performance on Complex Tasks (CLM)}
\begin{figure}[!t]
\centering
\includegraphics[width=\columnwidth]{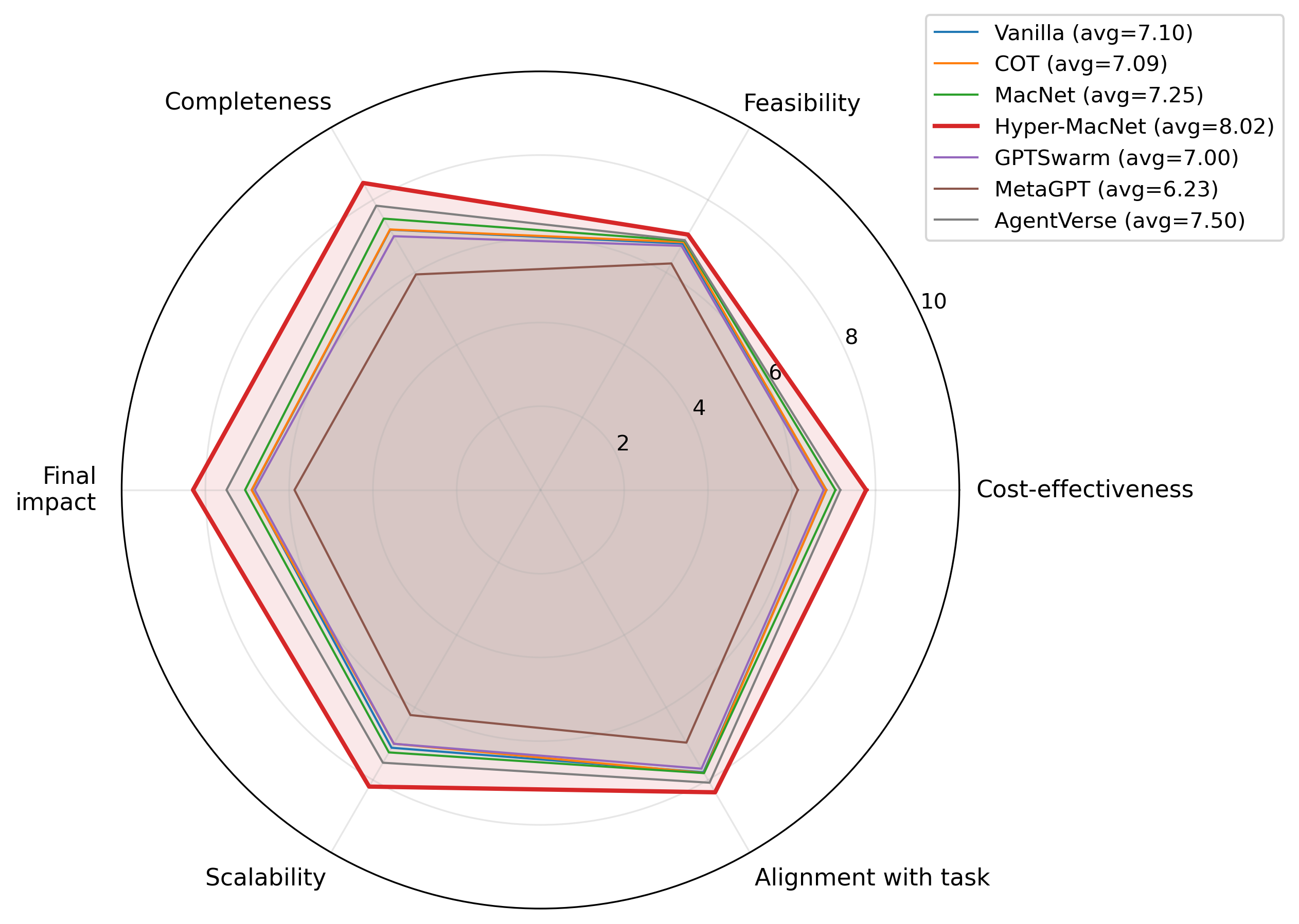}
\caption{Six-dimensional CLM scores averaged over tasks and LLM judges. Table~\ref{tab:clm_dimensions} reports the corresponding percentage changes from Vanilla.}
\label{fig:clm_radar}
\end{figure}

\textsc{HYPER-MACNET} obtains an average rank of $1.34 \pm 0.62$ across tasks and judges, with the lowest mean rank under each judge (Table~\ref{tab:clm_ranking}). AgentVerse is the strongest baseline by mean rank (3.15), followed by the random-topology MacNet variant (3.62).
Figure~\ref{fig:clm_radar} shows absolute scores across the six evaluation dimensions; Table~\ref{tab:clm_dimensions} reports relative differences from Vanilla. Appendix~\ref{app:human_calibration} compares the LLM-judge ordering with human rankings.

\definecolor{baselinegray}{HTML}{8A94A6}
\definecolor{hyperblue}{HTML}{2878B5}
\begin{figure*}[!t]
\centering
\begin{minipage}{0.49\textwidth}
\centering
\begin{tikzpicture}
\begin{axis}[
width=0.93\linewidth,height=5.0cm,
xmin=0,xmax=85,xtick={0,20,40,60,80},
ymin=0.25,ymax=3.75,ytick={1,3},
yticklabels={Full feasibility,CSR},
xlabel={Rate (\%)},
title={(a) Joint collaboration versus pairwise replacement},
title style={font=\small\bfseries},
tick label style={font=\scriptsize},label style={font=\scriptsize},
xmajorgrids=true,grid style={black!10},
axis y line*=left,axis x line*=bottom,
y axis line style={draw=none},ytick style={draw=none},
]
\addplot[black!30,line width=2.2pt] coordinates {(40.7,3) (73.3,3)};
\addplot[black!30,line width=2.2pt] coordinates {(12,1) (30,1)};
\addplot[only marks,mark=*,mark size=3.4pt,mark options={fill=baselinegray,draw=white,line width=0.5pt}] coordinates {(40.7,3) (12,1)};
\addplot[only marks,mark=*,mark size=3.4pt,mark options={fill=hyperblue,draw=white,line width=0.5pt}] coordinates {(73.3,3) (30,1)};
\node[font=\scriptsize,anchor=east] at (axis cs:39.5,3) {40.7\%};
\node[font=\scriptsize\bfseries,anchor=west] at (axis cs:74.5,3) {73.3\%};
\node[font=\scriptsize\bfseries] at (axis cs:57,3.43) {$\Delta$ +32.56 pp};
\node[font=\tiny] at (axis cs:57,2.62) {95\% CI [+19.86,+45.11]};
\node[font=\scriptsize,anchor=east] at (axis cs:10.8,1) {12\%};
\node[font=\scriptsize\bfseries,anchor=west] at (axis cs:31.2,1) {30\%};
\node[font=\scriptsize\bfseries] at (axis cs:21,1.43) {$\Delta$ +18 pp};
\node[font=\tiny] at (axis cs:21,0.62) {95\% CI [+2,+34]};
\end{axis}
\end{tikzpicture}
\end{minipage}\hfill
\begin{minipage}{0.49\textwidth}
\centering
\begin{tikzpicture}
\begin{axis}[
width=0.93\linewidth,height=5.0cm,
xmin=0,xmax=85,xtick={0,20,40,60,80},
ymin=0.25,ymax=3.75,ytick={1,3},
yticklabels={Full feasibility,CSR},
xlabel={Rate (\%)},
title={(b) Planner weights versus equal priorities},
title style={font=\small\bfseries},
tick label style={font=\scriptsize},label style={font=\scriptsize},
xmajorgrids=true,grid style={black!10},
axis y line*=left,axis x line*=bottom,
y axis line style={draw=none},ytick style={draw=none},
]
\addplot[black!30,line width=2.2pt] coordinates {(65.20,3) (73.29,3)};
\addplot[black!30,line width=2.2pt] coordinates {(26,1) (30,1)};
\addplot[only marks,mark=*,mark size=3.4pt,mark options={fill=baselinegray,draw=white,line width=0.5pt}] coordinates {(65.20,3) (26,1)};
\addplot[only marks,mark=*,mark size=3.4pt,mark options={fill=hyperblue,draw=white,line width=0.5pt}] coordinates {(73.29,3) (30,1)};
\node[font=\scriptsize,anchor=east] at (axis cs:64,3) {65.20\%};
\node[font=\scriptsize\bfseries,anchor=west] at (axis cs:74.5,3) {73.29\%};
\node[font=\scriptsize\bfseries] at (axis cs:69.25,3.43) {$\Delta$ +8.09 pp};
\node[font=\scriptsize,anchor=east] at (axis cs:24.8,1) {26\%};
\node[font=\scriptsize\bfseries,anchor=west] at (axis cs:31.2,1) {30\%};
\node[font=\scriptsize\bfseries] at (axis cs:28,1.43) {$\Delta$ +4 pp};
\end{axis}
\end{tikzpicture}
\end{minipage}
\caption{Controlled mechanism analyses on the same 50 CLM tasks. Gray and blue markers denote the control and proposed conditions, respectively. Panel (a) includes paired bootstrap confidence intervals for the differences.}
\label{fig:controlled_ablations}
\end{figure*}
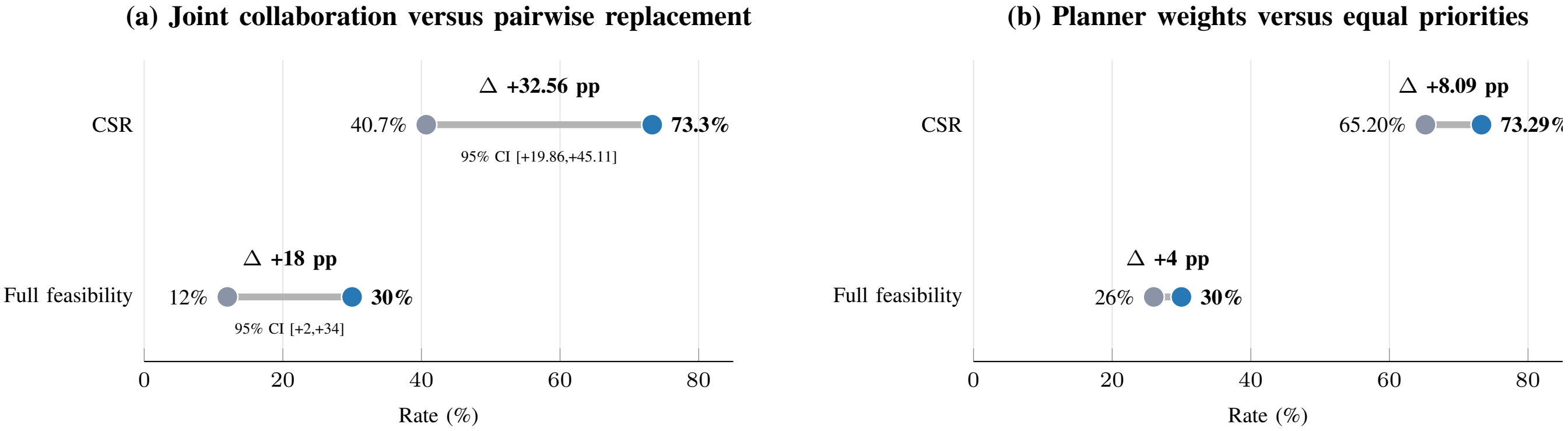

\begin{figure*}[!b]
    \centering
    \includegraphics[width=\textwidth]{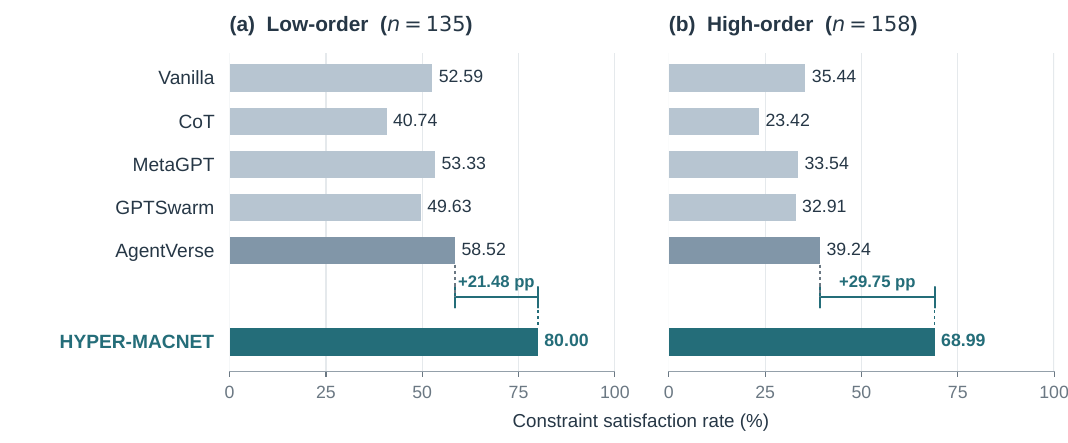}
    \caption{Constraint satisfaction by coupling order. Rates are pooled across constraints in each group ($n=135$ and $n=158$); brackets show the margin over the strongest baseline in percentage points.}
    \label{fig:clm_coupling}
\end{figure*}
\subsection{Controlled Mechanism Analyses}
\label{sec:controlled_mechanisms}
We compare two ways of completing the same subtask on 50 CLM tasks. In the joint condition, the assigned agents work on a common artifact in the hyperedge workspace. In the pairwise condition, members of that same team exchange messages in pairs. Both conditions pass subtask results through the shared blackboard to the same final summarizer. The decomposition, DAG, planner output, agents, roles, prompts, backbone, collaboration mode, and 16,384-token budget remain fixed. For each evaluated method, let $H_t$ denote the hard constraints of task $t$ and $y_{t,h}$ its label for constraint $h$. Constraint Satisfaction Rate (CSR) is the mean fraction of satisfied constraints per task. Full Feasibility (FF) is the fraction of tasks for which every constraint is satisfied:
\begin{align}
\mathrm{CSR}&=\frac{1}{|\mathcal T|}\sum_{t\in\mathcal T}
\frac{\sum_{h\in H_t}\mathbf 1[y_{t,h}=\mathrm{SATISFIED}]}{|H_t|},\\
\mathrm{FF}&=\frac{1}{|\mathcal T|}\sum_{t\in\mathcal T}
\mathbf 1[\forall h\in H_t,\ y_{t,h}=\mathrm{SATISFIED}].
\end{align}
PARTIAL, VIOLATED, and UNVERIFIABLE all count as non-satisfied. Joint collaboration achieves CSR of 73.3\%, compared with 40.7\% for pairwise collaboration, a difference of 32.56 percentage points before rounding (Fig.~\ref{fig:controlled_ablations}(a)). FF is 30\% versus 12\%, a difference of 18 points. Confidence intervals are computed from 100,000 task-level paired bootstrap resamples.

Appendix~\ref{app:constraint_protocol} describes task sampling, atomic-constraint extraction, candidate randomization, and blinded labeling.

The planner weight $w_k$ orders ready hyperedges subject to DAG precedence, determining the blackboard snapshot available to later executions. It also conditions canonicalization and final synthesis through the corresponding prompts. In the equal-priority condition, each task's weights are replaced by their mean; the DAG, collaboration modes, call structure, and non-weight initial inputs remain fixed. Execution order and the resulting intermediate context may change. CSR is 73.29\% with planner weights and 65.20\% with equal priority; FF is 30\% and 26\%, respectively (Fig.~\ref{fig:controlled_ablations}(b)). The differences reflect both priority-based scheduling and weight-conditioned prompts.

\subsection{Ablation Studies}

\begin{table}[t]
    \centering
    \scriptsize
    \setlength{\tabcolsep}{3pt}
    \renewcommand{\arraystretch}{1.06}
    \caption{Component ablations. CLM is the mean relative improvement over Vanilla; other entries are task scores.}
    \label{tab:ablation}
    \begin{tabular}{@{}lcccc@{}}
        \toprule
        \textbf{Methods}
            & \textbf{CLM} & \textbf{MMLU\_hard} & \textbf{GSM8K} & \textbf{HumanEval} \\
        \midrule
        \textbf{\textsc{HYPER-MACNET (Full)}}
            & \textbf{15.48} & \textbf{60.09} & \textbf{79.63} & \textbf{71.34} \\
        \midrule
        w/o Task DAG \,(\textsc{NoDAG})
            & 12.26 & 55.24 & 77.26 & 67.07 \\
        w/o Hyperedges \,(\textsc{NoHyperEdge})
            & 13.30 & 52.36 & 75.81 & 63.41 \\
        w/o Mode Switching \,(\textsc{SingleMode})
            & 11.68 & 56.20 & 77.71 & 68.90 \\
        \bottomrule
    \end{tabular}
\end{table}

Table~\ref{tab:ablation} compares three component ablations. The CLM column measures relative improvement over Vanilla; the other columns report benchmark scores on their respective scales. \textsc{NoDAG} removes hyperedge precedence relations but retains planner-generated subtasks, teams, weights, and collaboration modes, making all units immediately eligible for priority-based execution. \textsc{NoHyperEdge} replaces within-group joint collaboration with separately generated agent outputs passed to the same final summarizer. \textsc{SingleMode} applies Consensus to every hyperedge while retaining the teams and DAG.

Removing the task DAG, hyperedges, or mode switching lowers the CLM value from $15.48$ to $12.26$, $13.30$, and $11.68$, respectively. Each ablation also lowers all three standard-benchmark scores. The matched replacement study in Fig.~\ref{fig:controlled_ablations}(a) separately compares joint and pairwise collaboration.

\subsection{Constraint Satisfaction by Coupling Order}
\label{sec:coupling_order}
We classify the 293 atomic constraints by the number of semantically interacting requirements: one or two (low-order) and three or more (high-order). We retain the original joint-collaboration labels and assess the five baselines against the same fixed set of task requirements using the same satisfaction criteria. As shown in Fig.~\ref{fig:clm_coupling}, \textsc{HYPER-MACNET} satisfies 80.00\% of the low-order constraints and 68.99\% of the high-order constraints. Its advantage over AgentVerse, the strongest baseline in both groups, increases from 21.48 to 29.75 percentage points. The same pattern holds against all five baselines, with an average margin of 29.04 points for low-order constraints and 36.08 points for high-order constraints. The wider high-order margin is consistent with teams resolving coupled requirements within a hyperedge and carrying those commitments into later subtasks through predecessor records.

\section{Conclusion}
\textsc{HYPER-MACNET} separates the organization of task-specific agent teams from the dependencies between their outputs. Executable hyperedges specify within-team collaboration, while predecessor-aware records carry intermediate commitments across subtasks. The framework achieves the highest macro-average on three standard benchmarks and the lowest mean rank on CLM among the evaluated methods. Joint collaboration improves constraint satisfaction and full feasibility under a matched pairwise comparison with shared blackboard access. Across the five additional baselines, the advantage in constraint satisfaction is larger for high-order than for low-order constraints.

\appendices
\section{Algorithmic Details}
\label{app:algorithms}
Algorithm~\ref{alg:hyperedge} expands the collaboration step in Algorithm~\ref{alg:overview}: it assembles context, selects a protocol, assigns roles, and executes the team interaction. The subsequent canonicalization call checks the result against predecessor records before updating the blackboard.
\begin{algorithm}[!htb]
\caption{Hyperedge collaboration subroutine}
\label{alg:hyperedge}
\begin{algorithmic}[1]
\REQUIRE Hyperedge $e_k$, subtask $\tau_k$, team $\mathcal A_k$, predecessor records $R_k$, blackboard $\mathcal B$
\STATE $\mathcal C_k\leftarrow(\tau_k,R_k,\mathcal B)$
\STATE $m_k\leftarrow\pi_{\mathrm{mode}}(\tau_k,e_k)$; assign roles and instantiate $\Pi_k$
\IF{$m_k=\mathrm{Consensus}$}
\STATE Collect drafts and critiques; jointly integrate them
\ELSIF{$m_k=\mathrm{Sequential}$}
\STATE Order agents and pass the artifact through each stage
\ELSIF{$m_k=\mathrm{Brainstorming}$}
\STATE Generate parallel proposals and distill them
\ELSIF{$m_k=\mathrm{Leader/Decider}$}
\STATE Collect evidence and let the designated decider resolve conflicts
\ELSIF{$m_k=\mathrm{Supervisor/Critic}$}
\STATE Produce a draft, review it, and perform one revision
\ENDIF
\STATE Update local states and \textbf{return} the hyperedge artifact $y_k$
\end{algorithmic}
\end{algorithm}

\subsection{Deterministic Router and Mode Traces}
\label{app:router_details}
The router scores fixed lexical cues in the subtask description and skill tags without an LLM call. It selects the highest-scoring mode and defaults to Consensus if no cue matches. Ties follow the order Consensus $>$ Supervisor $>$ Leader/Decider $>$ Sequential $>$ Brainstorming. Planner weights determine execution priority among ready hyperedges, not mode selection. Each completed hyperedge requires one additional canonicalization call before its record is written to the blackboard. Thus, for a completed execution, the collaboration and canonicalization stages account for $\sum_{k=1}^{M}(c(m_k,n_k)+1)$ logical model calls, where $c(m_k,n_k)$ is the within-team call count in Table~\ref{tab:mode_traces}.

Table~\ref{tab:router_cues} lists the English lexical cues used in the reported experiments and the deterministic role assignment.
\begin{table}[!hb]
\centering
\scriptsize
\setlength{\tabcolsep}{2.5pt}
\renewcommand{\arraystretch}{1.06}
\caption{Evaluated mode cues and deterministic role assignment.}
\label{tab:router_cues}
\begin{tabular}{>{\raggedright\arraybackslash}p{0.22\columnwidth}>{\raggedright\arraybackslash}p{0.37\columnwidth}>{\raggedright\arraybackslash}p{0.30\columnwidth}}
\toprule
\textbf{Mode} & \textbf{English cues} & \textbf{Role assignment}\\
\midrule
Consensus & coupled; consistency; trade-off & first agent integrates\\
Sequential & staged; pipeline; phase & planner order\\
Brainstorming & candidate; exploration; diverse & last agent integrates\\
Leader/Decider & go/no-go; decision & first agent leads\\
Supervisor/Critic & audit; compliance & last agent supervises\\
\bottomrule
\end{tabular}
\end{table}

\begin{table}[t]
\centering
\scriptsize
\setlength{\tabcolsep}{3pt}
\renewcommand{\arraystretch}{1.08}
\caption{Within-hyperedge traces for a team of $n$ agents.}
\label{tab:mode_traces}
\begin{tabular}{>{\raggedright\arraybackslash}p{0.21\columnwidth}>{\raggedright\arraybackslash}p{0.45\columnwidth}>{\raggedright\arraybackslash}p{0.23\columnwidth}}
\toprule
\textbf{Mode} & \textbf{Trace} & \textbf{Calls / stop}\\
\midrule
Consensus & $n$ proposals, $n$ critiques, integrator & $2n+1$; integration\\
Sequential & Ordered refinement by all agents & $n$; final agent\\
Brainstorming & $n-1$ proposers, integrator & $n$; integration\\
Leader/Decider & $n-1$ advisors, leader decision & $n$; decision\\
Supervisor/Critic & Draft, review, revision & 3; one revision\\
\bottomrule
\end{tabular}
\end{table}

\begin{figure*}[t]
\centering
\includegraphics[width=0.9\textwidth]{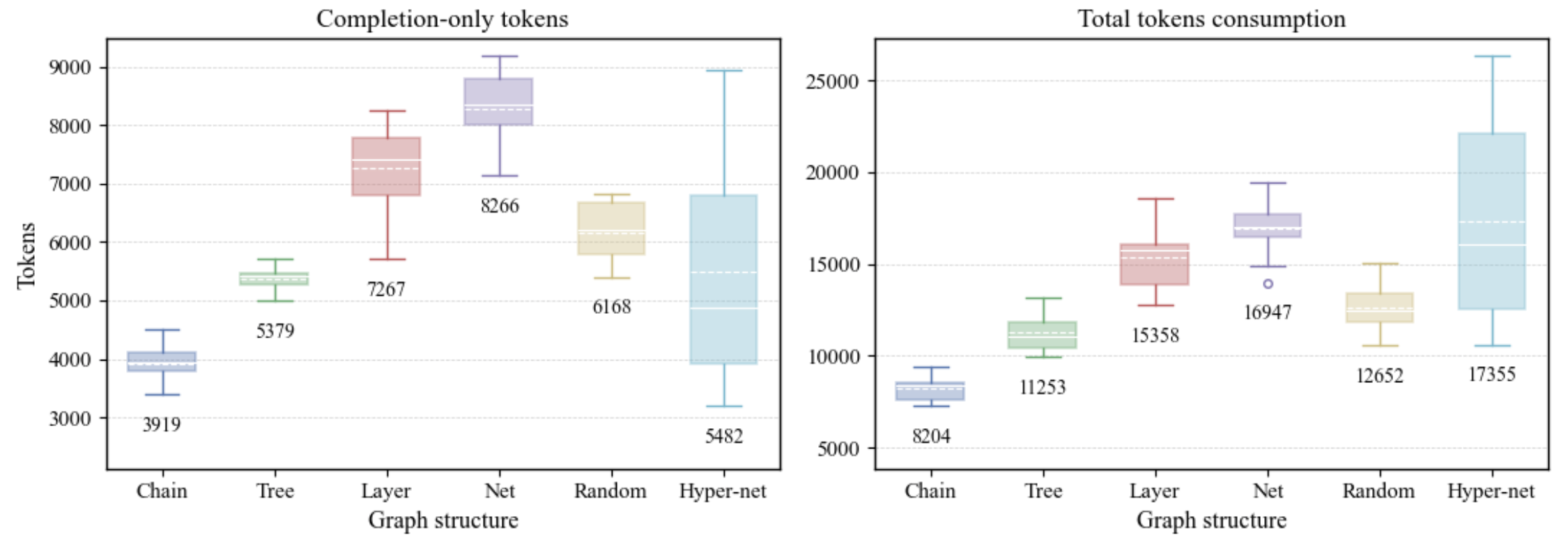}
\caption{CLM completion and total token usage under different collaboration topologies. Hyper-net denotes \textsc{HYPER-MACNET}.}
\label{fig:token}
\end{figure*}

\section{Additional Experiments}
\label{app:exps}
\subsection{Standard Benchmark Setting}
MMLU\_hard contains all 1000 test questions from seven MMLU subjects: abstract algebra (100), college computer science (100), college mathematics (100), college physics (102), high-school mathematics (270), high-school statistics (216), and machine learning (112). Each item is identified by its official subject name and zero-based test-split row index.

\subsection{Hard-Constraint Evaluation Protocol}
\label{app:constraint_protocol}
The controlled analyses use a common subset of 50 tasks sampled uniformly without replacement from CLM's 110 tasks. Atomic constraints are extracted from each task prompt before candidate identities are revealed. The evaluation files contain 293 constraints, averaging 5.86 per task (range: 5--8). Before labeling, method names are removed and candidate order is randomized independently for each task. Labels are attached to individual candidate--constraint pairs, and CSR and FF are then computed separately for each collaboration condition using the task-level definitions in Section~\ref{sec:controlled_mechanisms}. Each constraint receives one of four labels: \textsc{Satisfied}, \textsc{Partial}, \textsc{Violated}, or \textsc{Unverifiable}. The comparison files contain one complete label set per candidate pair. Ties are retained, and no majority-vote adjudication is used. Inter-rater agreement is not reported because only one label set is available.

\subsection{Inference Cost under Different Collaboration Topologies}
For the CLM cost comparison, we hold the backbone, five-agent team size, and prompts fixed and vary MacNet's static topology across Chain, Tree, Layer, Net, and Random. Figure~\ref{fig:token} shows the completion-token and total-token distributions for these variants and \textsc{HYPER-MACNET}. The proposed method uses fewer completion tokens than some static topologies, while its total-token distribution extends to higher values. The fixed output-token budget does not equate total inference consumption, and the results indicate a quality--cost trade-off.

\section{LLM-as-a-Judge Protocol}
\label{app:impl}
CLM tasks admit multiple solutions with different structures and trade-offs,
such as feasibility versus completeness. A single reference answer is
therefore insufficient for evaluation. We use an LLM-as-a-judge protocol
to score and rank complete solutions against a common rubric.

\subsection{Candidate Collection and Judging Models}
Four LLMs independently score and rank each method's final output against the task requirements:
\texttt{GPT-5.4}, \texttt{Gemini3.1-Pro}, \texttt{Claude-Opus}, and
\texttt{DeepSeek-V4}.

\subsection{Anonymization and Randomization}
We remove source-identifying information from the candidate solutions and
randomize their order independently for each task to reduce identity and
presentation biases. All judges receive the same evaluation prompt and rubric.

\subsection{Scoring Dimensions and Rubric Prompt}
\label{app:judge_rubric}

Each candidate is evaluated along six dimensions on a 10-point scale
(rounded to two decimals; baseline score $6.00$). We use the following
anchor rubric for calibration. Scores may take intermediate values
(e.g., $7.50$) when a solution falls between anchors. The first dimension
evaluates the implementation and operating cost of the proposed solution,
not the inference-token cost used to generate it.

\paragraph{(1) Solution cost-effectiveness}
\begin{itemize}
    \item \textbf{3-point anchor:} The proposed solution imposes
    disproportionate implementation or operating cost for marginal task
    benefit; clear resource waste or ``overkill''.
    \item \textbf{6-point anchor:} The proposed resource demands are broadly
    proportional to the expected outcome; neither notably efficient nor
    wasteful.
    \item \textbf{9-point anchor:} The proposed solution combines a strong
    task outcome with low implementation and operating overhead.
\end{itemize}

\paragraph{(2) Feasibility}
\begin{itemize}
    \item \textbf{3-point anchor:} Relies on unavailable capabilities,
    unrealistic assumptions, or extremely complex execution steps; high
    risk of failure in practice.
    \item \textbf{6-point anchor:} Logically sound and implementable, but
    requires non-trivial expertise, engineering effort, or a standard
    development/execution cycle.
    \item \textbf{9-point anchor:} Simple, actionable, and near plug-and-play;
    clear steps with low barrier to execution; minimal dependency on special
    resources.
\end{itemize}

\paragraph{(3) Completeness}
\begin{itemize}
    \item \textbf{3-point anchor:} Missing essential steps; unclear or absent
    input/output specification; ignores boundary conditions and potential
    failure modes.
    \item \textbf{6-point anchor:} Covers the main workflow and solves the
    nominal case, but has gaps for edge cases, exceptions, or secondary
    constraints.
    \item \textbf{9-point anchor:} End-to-end and logically tight; clearly
    specifies inputs/outputs; proactively addresses exceptions, edge cases,
    and includes fallback or contingency plans.
\end{itemize}

\paragraph{(4) Final impact}
\begin{itemize}
    \item \textbf{3-point anchor:} Fails to solve the task or introduces new
    bugs/safety issues; produces negative or misleading outcomes.
    \item \textbf{6-point anchor:} Resolves the explicit problem but results
    are mediocre or rough; ``works'' without notable quality, efficiency, or
    clarity.
    \item \textbf{9-point anchor:} High-quality outcome that exceeds baseline
    expectations; efficient, clean, and well-structured; demonstrates strong
    professional judgment and execution.
\end{itemize}

\paragraph{(5) Scalability / extensibility}
\begin{itemize}
    \item \textbf{3-point anchor:} Highly coupled and hard-coded; brittle;
    one-off solution that is difficult to reuse or adapt; small changes
    require large rewrites.
    \item \textbf{6-point anchor:} Moderately modular; exposes basic
    parameters/interfaces; can accommodate a reasonable range of requirement
    changes.
    \item \textbf{9-point anchor:} Highly decoupled and modular; designed for
    reuse and iteration; easy to migrate, extend, and evolve into a general
    component.
\end{itemize}

\paragraph{(6) Alignment with task requirements}
\begin{itemize}
    \item \textbf{3-point anchor:} Severely violates explicit constraints,
    uses prohibited tools/methods, or is substantially off-topic.
    \item \textbf{6-point anchor:} Satisfies the core requirements but has
    minor deviations in secondary constraints (e.g., format, length, or
    non-critical instructions).
    \item \textbf{9-point anchor:} Strictly follows all explicit and implicit
    instructions; matches constraints with near machine-level precision.
\end{itemize}

\paragraph{Self-consistency constraint}
We apply a judging consistency rule: when a solution is rated as low
feasibility, its final impact should typically not
exceed the high-point anchor, to avoid rewarding impractical but superficially
impressive proposals.

\subsection{Stability and Consistency Analysis}
\label{app:stability_consistency}

We assess score consistency and ranking stability across repeated judging.
Each judge evaluates the seven methods ten times, with candidate order
randomized again in each run and the evaluation prompt held fixed.
This yields $K=10$ outcomes per method.

\paragraph{Score consistency (ICC)}
We use a consistency-form intraclass correlation coefficient to assess
the reproducibility of method scores across repeated judging.
Let $x_{ij}$ denote the scalar score of method $i\in\{1,\dots,N\}$ in repeat
$j\in\{1,\dots,K\}$, where $N=7$ and $K=10$.
Define means
\[
\bar x_{i\cdot}=\frac{1}{K}\sum_{j=1}^{K}x_{ij},\quad
\bar x_{\cdot j}=\frac{1}{N}\sum_{i=1}^{N}x_{ij},\quad
\]
\[
\bar x_{\cdot\cdot}=\frac{1}{NK}\sum_{i=1}^{N}\sum_{j=1}^{K}x_{ij}.
\]
We compute the two-way ANOVA mean squares
\[
MS_R=\frac{K\sum_{i=1}^{N}(\bar x_{i\cdot}-\bar x_{\cdot\cdot})^2}{N-1},\quad
\]
\[
MS_E=\frac{\sum_{i=1}^{N}\sum_{j=1}^{K}(x_{ij}-\bar x_{i\cdot}-\bar x_{\cdot j}+\bar x_{\cdot\cdot})^2}{(N-1)(K-1)}.
\]
We report the two-way mixed-effects, consistency, average-measures coefficient
ICC$(3,K)$:
\[
\mathrm{ICC}(3,K)=\frac{MS_R-MS_E}{MS_R},
\]
with $K=10$. A higher value indicates that the mean score over repeated judging
runs is more reproducible.

\paragraph{Ranking stability (Kendall's $W$)}
Ranking stability measures whether the \emph{relative ordering} of methods is
consistent across repeated judging.
Let $r_{ij}$ be the rank of method $i\in\{1,\dots,M\}$ in repeat
$j\in\{1,\dots,K\}$, with $M=7$ and $K=10$ (smaller rank is better). Define
rank sums
\[
R_i=\sum_{j=1}^{K}r_{ij},\quad
\bar R=\frac{1}{M}\sum_{i=1}^{M}R_i,
\]
and dispersion
\[
S=\sum_{i=1}^{M}(R_i-\bar R)^2.
\]
When tied ranks occur, we assign their midranks for concordance analysis.
Let $u_{jg}$ be the size of tied group $g$ in repeat $j$, and define
\[
C_j=\sum_g(u_{jg}^{3}-u_{jg}).
\]
Kendall's coefficient of concordance with tie correction is
\[
W=\frac{12S}{K^2(M^3-M)-K\sum_{j=1}^{K}C_j}.
\]
For a nonzero denominator, $W\in[0,1]$, with larger values indicating greater
agreement among repeated rankings. Without ties, $C_j=0$ for all repeats,
recovering $W=12S/[K^2(M^3-M)]$. If every method is tied in every repeat,
concordance is undefined.

\begin{table}[!t]
    \centering
    \scriptsize
    \setlength{\tabcolsep}{2.2pt}
    \renewcommand{\arraystretch}{1.06}
    \caption{Judge consistency and ranking stability across four LLMs.}
    \label{tab:judge_stability}
    \begin{tabular}{lcccc}
        \toprule
        \rowcolor{black!5}
        \textbf{Dimension} & \textbf{Claude} & \textbf{DeepSeek} & \textbf{Gemini} & \textbf{GPT} \\
        \midrule

        \multicolumn{5}{c}{\emph{Score consistency ICC (3,10) }} \\
        \midrule
        Solution cost            & 0.9777 & 0.9798 & 0.9643 & 0.9494 \\
        Feasibility             & 0.9424 & 0.8720 & 0.9389 & 0.9588 \\
        Completeness            & 0.9811 & 0.9807 & 0.9729 & 0.9785 \\
        Final impact             & 0.9687 & 0.9856 & 0.9809 & 0.9744 \\
        Scalability            & 0.9807 & 0.9799 & 0.9761 & 0.9678 \\
        Alignment with task           & 0.8805 & 0.7882 & 0.9365 & 0.9386 \\
        \midrule
        \multicolumn{5}{c}{\emph{Ranking stability (Kendall's $W$)}} \\
        \midrule
        Rank                & 0.8736 & 0.8407 & 0.8407 & 0.8593 \\

        \bottomrule
    \end{tabular}
\end{table}

ICC$(3,10)$ exceeds 0.94 for 18 of the 24 judge--dimension combinations
(Table~\ref{tab:judge_stability}). Kendall's $W$ ranges from 0.8407 to 0.8736
across judges.

\subsection{Human Calibration}
\label{app:human_calibration}
We randomly sampled 50 of the 110 CLM tasks. Ten raters independently ranked all seven methods on each sampled task, yielding 500 rater--task rankings. Method names and provenance were hidden, so raters did not know which output came from \textsc{HYPER-MACNET}. Candidate order was randomized once per task and shared by all ten raters. Ties used competition ranking (e.g., $1,1,3$), with tied-first outputs counted as rank 1.

\textsc{HYPER-MACNET} is ranked first, including tied-first cases, in 431 of 500 rankings (86.2\%). This statistic is computed over rater--task pairs. Excluding tied-first cases, the unique-first count is 400/500 (80.0\%). Human inter-rater concordance is summarized by task-level Kendall's $W$, with a mean of 0.73 and a standard deviation of 0.12. For concordance, the ten raters replace the ten judging repeats in the formulation above. Tied methods receive midranks for this calculation; competition ranks are retained for first-place counts and human--judge ranking calibration. To compare human and LLM-judge orderings, we average each method's competition rank across the ten raters. The LLM ordering $\pi_t^L$ is obtained by averaging the method ranks over the four judge models and ten repeated judging runs for task $t$. With $M$ methods, the mean human rank $\bar q_{t,m}$ is converted to relevance $\mathrm{rel}_{t,m}=M-\bar q_{t,m}$. For LLM-judge ordering $\pi_t^L$,
\begin{align}
\mathrm{DCG}_t@3&=\sum_{i=1}^{3}
\frac{2^{\mathrm{rel}_{t,\pi_t^L(i)}}-1}{\log_2(i+1)},\\
\mathrm{NDCG}@3&=\frac{1}{50}\sum_{t=1}^{50}
\frac{\mathrm{DCG}_t@3}{\mathrm{IDCG}_t@3}=81.9\%.
\end{align}
Here $\mathrm{IDCG}_t@3$ orders methods by ascending mean human rank, so the reported value measures top-three agreement between the two rankings.

\section{CLM Dataset Description}
\label{app:figtab}
CLM comprises 110 cross-domain, multi-step tasks. Each task specifies an objective, associated requirements, and the requested output format.
\subsection{Construction and Quality Control}
We drafted CLM scenarios with LLM assistance and edited them to specify the objective, constraints, and required output. We retained tasks whose requirements could be expressed in a form suitable for auditing, then reviewed the set for domain coverage and internal consistency. The representative task below illustrates the scenario format.

\subsection{Taxonomy and Distribution}
The six application areas and task counts are Aerospace, Physics and Manufacturing (24); Life Sciences and Healthcare (22); Energy, Environment and Agriculture (19); Computing, Network and AI Security (18); Smart Cities and Infrastructure (15); and Social, Digital Finance and Logistics (12). Topics include orbital-debris removal, surgical robotics, carbon capture, post-quantum cryptography, V2X resilience, and algorithmic-bias auditing. Tasks average three to four high-level requirement clauses, covering physical/temporal, safety/robustness, economic/resource, and ethical/compliance constraints. Appendix~\ref{app:constraint_protocol} describes their decomposition into atomic checks.

\subsection{Representative Task and Output Prompt}
\paragraph{CLM fraud-detection task (abridged translation)}
During peak traffic, the gap between event time and processing time exceeds 1.2 seconds. The fraud detector misclassifies 28\% of transaction flows as low risk, against a maximum of 12\%. The task asks for a policy that adjusts watermark delay and clears retained state.

Waiting longer allows more late events to enter the fraud check but delays the decision, while clearing state too early can discard information needed to classify those events.

\paragraph{Shared output instructions}
Each method is asked for a complete Markdown solution with \textbf{Problem Analysis}, \textbf{Solution}, \textbf{Key Points}, and \textbf{Expected Results}; actionable steps; code blocks if needed; and no preface, concluding remarks, or placeholders.

\bibliographystyle{IEEEtran}
\bibliography{references}
\end{document}